\documentclass[11pt,a4paper]{article}
\usepackage[margin=28mm,top=26mm,bottom=26mm]{geometry}
\usepackage[T1]{fontenc}
\usepackage{mathpazo,microtype,amsmath,amssymb,amsthm,mathtools}
\usepackage{booktabs,enumitem,xcolor,needspace}
\definecolor{blueblack}{HTML}{14465E}
\usepackage[colorlinks,allcolors=blueblack,pdfauthor={Peter Bro Miltersen},
pdftitle={Strategy recovery for recursive games in polynomial time}]{hyperref}
\usepackage[capitalise,noabbrev]{cleveref}
\newcommand{\eps}{\varepsilon}
\newcommand{\Q}{\mathbb Q}

\newcommand{\Z}{\mathbb Z}
\newcommand{\E}{\mathbb E}
\newcommand{\val}{\operatorname{val}}
\newcommand{\poly}{\operatorname{poly}}
\newcommand{\one}{\mathbf 1}

\newcommand{\doi}[1]{\href{https://doi.org/#1}{doi:\nolinkurl{#1}}}
\newcommand{\ax}[1]{\href{https://arxiv.org/abs/#1}{arXiv:#1}}
\newcommand{\lead}[1]{\par\medskip\noindent\textbf{#1}\enspace}
\newtheorem{theorem}{Theorem}
\newtheorem{lemma}[theorem]{Lemma}
\newtheorem{corollary}[theorem]{Corollary}
\newtheorem{proposition}[theorem]{Proposition}
\setlist{itemsep=2pt,topsep=5pt,leftmargin=*}
\title{\vspace{-2.1em}\LARGE\bfseries Strategy recovery for recursive games\\[2pt] in polynomial time}
\author{Peter Bro Miltersen}
\date{\today\vspace{-1.3em}}
\begin{document}
\maketitle
\enlargethispage{1.1\baselineskip}

\begin{abstract}
We study the \emph{strategy recovery} problem for finite recursive games with
rational transition probabilities and payoffs. That is, given such a game and an
exact real univariate representation of its algebraic value vector, we
wish to compute for each player a symbolically represented monomial family
of near-optimal strategies in the sense of Frederiksen and Miltersen.
We show how to perform both this transformation (from the value vector to
a pair of strategy families) and its converse (from a pair of strategy
families to the value vector) in polynomial time.

Combining our results with recent breakthroughs by Asadi, Chatterjee,
Ibsen-Jensen and Totzke and by Peng on approximating the values of
stochastic games, we obtain an \emph{output-polynomial-time algorithm
for solving recursive games exactly}. To be precise, given just the game
as input, the algorithm computes a dense real univariate representation
of its value vector in time polynomial in the size of the game and the
bit length of a \emph{shortest} such representation.
\end{abstract}

\section{Introduction}

In a recursive game, as introduced by Everett~\cite{Everett}, the players
choose actions simultaneously and independently at the current position.
The actions determine a probability distribution on the next position.
On reaching an absorbing position, play ends and Player~II pays Player~I
an amount specified by that position, possibly negative. Infinite play
pays zero. Player~I maximizes and Player~II minimizes the expected payoff.
We consider finite games with perfect observation of positions and past
actions.

Everett proved that every such game has a value vector, with one entry
for each choice of starting position. For every $\eps>0$, each player has
a stationary strategy that is $\eps$-optimal from every starting position.
A stationary strategy specifies a distribution on actions at each
nonabsorbing position, to be used on every visit. A player need not have
an optimal strategy, even if we allow strategies that depend on the
entire history.

We are interested in computing the value vector and strategies for
approaching it in a standard discrete model of computation. Even when
the transition probabilities and payoffs are rational, as we assume
throughout, we face two problems of representation.
\begin{enumerate}
\item The values may be irrational, though they are algebraic by
Tarski's principle applied to Everett's characterization of the value vector.
\item For each player we want an $\eps$-optimal strategy for every
$\eps>0$. Such a family of strategies is a priori an infinite object.
\end{enumerate}

\Needspace{8\baselineskip}
For the first problem we follow Hansen et al.~\cite{HKLMT} in using
isolating intervals to specify real algebraic numbers. We represent
all the values by means of a single real root, as in
Miltersen~\cite[Definition~4.1]{M}. A \emph{common real univariate
representation} (RUR) of a list of numbers specifies a real root $\theta$
of a square-free integer polynomial $F$ by a rational isolating interval.
The numbers are given as
\[
                G_1(\theta)/G_0(\theta),\ldots,G_b(\theta)/G_0(\theta),
                \qquad G_0(\theta)\ne0,
\]
where the $G_j$ are rational polynomials.

For the second problem, Frederiksen and Miltersen~\cite{FM} showed that
both players can use \emph{monomial families} of stationary strategies
(see \cite[Section~2]{M} for corrections to the proof). In such a family,
at each nonabsorbing position one action gets the probability left over
when every other action $a$ has been assigned probability
\[
                            c_a\eps^{k_a},
             \qquad c_a\ge0,\quad k_a\in\Z_{\ge0}.
\]
The coefficients and exponents can depend on the position and the player,
but one choice of these data gives $\eps$-optimal strategies for every
sufficiently small $\eps>0$. Moreover, the coefficients can be chosen
to be algebraic~\cite[Theorem~4.2]{M}. Thus we can give a finite
description of a pair of such families, using a common RUR for their
coefficients.

In their study of stochastic games of perfect information, Andersson
and Miltersen~\cite[Theorem~2]{AM} used the term \emph{strategy recovery}
for the problem of computing optimal strategies given the value vector.
They showed that for finite recursive games of perfect information one can recover
a pair of optimal pure positional strategies in \emph{linear time}.

We study the corresponding problem for general finite recursive games,
in which the players may move simultaneously. Given the game and an RUR
of its value vector, we wish to compute a pair of monomial families
approaching it, one for each player. We also consider the
converse problem of computing the value vector given the game and such
a pair of families. \emph{Our main result is that both problems can be
solved in polynomial time.}

We make this statement precise. We write $L$ for the bit length of the
explicit game table, with rational numbers given in binary.
Let $S$ be the set of nonabsorbing positions, $N=|S|\ge1$, and $v_s$
the value at $s$. We write $v=(v_s)_{s\in S}$. This is the entire
vector we wish to compute, since the values at the absorbing positions
are given in the input.

For the strategies we want a pair of monomial families and one positive
dyadic number $\eps_0$. For every $0<\eps\le\eps_0$ and every initial
position $s$, Player~I must guarantee an expected payoff of at least
$v_s-\eps$ and Player~II an expected payoff of at most $v_s+\eps$.
Each guarantee is against all strategies of the opponent, including
strategies depending on the entire history. We call such a pair of
families \emph{near-optimal}. We use the term \emph{solution} for either
the value vector or a near-optimal pair of monomial families together
with its endpoint.

For each player at each nonabsorbing position the description specifies the action
getting the balance, flags zero probabilities among the other actions
and gives the positive coefficients and the nonnegative integer exponents
for the remaining actions. The exponents are written in binary.
The description of the strategies need not include the values.

We use one RUR for all values or for all coefficients of both families.
We count the full binary length, including the root identifier and all
coefficients through the actual degree of each polynomial, even the zero
coefficients. Thus a monomial of degree $2^N$ in $\eps$ takes only $N+1$
bits to specify its exponent, whereas a defining polynomial $F$ of that
degree requires at least $2^N+1$ coefficient slots. For a family for just
one player we use the same conventions, including the endpoint.

\Needspace{12\baselineskip}
\begin{theorem}[Strategy recovery and its converse]\label{thm:equiv}
Given a finite rational recursive game and its value vector, one can
compute a near-optimal pair of monomial families. Conversely, given
the game and such a pair, one can compute its value vector. Both
computations take deterministic time polynomial in $L$ and the bit
length of the supplied solution.

For each player separately, the field generated over $\Q$ by the
coefficients of any near-optimal monomial family for that player contains
\[
                         K=\Q(v_s:s\in S).
\]
One can choose the two families so that each generates exactly $K$.
\end{theorem}

Thus, if all the values are rational, rational coefficients suffice
for both players. If even one value is irrational, \emph{each} player
needs an irrational coefficient.

\lead{Solving the game from scratch.}
We now ask how to compute both kinds of solutions given only the game. Recent breakthroughs by Asadi, Chatterjee, Ibsen-Jensen and
Totzke~\cite[Theorem~1.1]{ACIT} and by Peng~\cite[Theorem~1.1]{Peng}
allow us to \emph{approximate} the values of a stochastic game with mean
payoff in time polynomial in the input length and the number of bits of
accuracy requested. Recursive games are a special case. Paying zero until
absorption and repeating the absorbing payoff forever gives the recursive
payoff as the limit of the averages. For recursive games we can combine
these approximation algorithms with our algorithm for strategy recovery
to compute the values \emph{exactly}.

Let $B_v$ be the length of a shortest description of the value vector
and $B_{\rm pair}$ the length of a shortest description of a valid pair
of families, including its endpoint. Theorem~\ref{thm:equiv} implies
that $L+B_v$ and $L+B_{\rm pair}$ are polynomially related.
At position $s$ let $d_s$ be the smaller of the two players' action
counts and put
\[
                     D=\prod_{s\in S}d_s,\qquad m=\max_{s\in S}d_s.
\]

\begin{theorem}[Solving the game from scratch]\label{thm:game}
There is a deterministic algorithm which, given only a finite rational
recursive game, computes its value vector and a near-optimal pair of
monomial families in time polynomial in $L+B_v$, hence also in time
polynomial in $L+B_{\rm pair}$. In fact, the time is polynomial in $L$
and the length of a shortest valid family for either player alone.
It is also bounded by a polynomial in $L$ and $D$. The algorithm uses
a common RUR of degree $[K:\Q]\le D$ and returns exponents at most $D-1$.
\end{theorem}

The algorithm needs no advance bound on the length of a solution.
Thus, even given a family for just one player, we can recover the
values in polynomial time by running the algorithm on the game alone.

We use the length of a \emph{shortest} description since an algorithm
could otherwise meet the bound simply by padding its output.

The previous bound on the time needed to compute a near-optimal pair of
monomial families was $L^{(N+1)^{O(N)}}$~\cite[Theorem~4.2]{M}.
In terms of the input parameters, \cref{thm:game} gives
$m^{O(N)}\poly(L)$, even if the player with more actions varies from
position to position. To our knowledge, this is the first
output-polynomial-time algorithm for computing the exact value vector of
a finite concurrent recursive game with an arbitrary number of positions.

\lead{General stochastic games.}
Since the recent breakthrough results on approximation apply to all
finite stochastic games with mean payoff, one might hope to extend
\cref{thm:game} to this class,
at least as far as computing the values is concerned. We show that such
an extension would solve a well-known open problem in computational
complexity. The problem $\mathrm{PosSLP}$ asks whether a straight-line
program using the constants 0 and 1, addition, subtraction and
multiplication outputs a positive integer.

\Needspace{9\baselineskip}
\begin{theorem}[Computing the values of stochastic games with mean payoff]\label{thm:posslp}
Suppose there is a deterministic algorithm that computes the value vector
of a finite rational stochastic game with mean payoff in time polynomial
in the size of the game and the bit length of a shortest dense RUR of
the vector. Then $\mathrm{PosSLP}\in\mathrm P$.

This holds even for games with deterministic transitions, two actions per
player at each position, stage payoffs in $\{0,1/2,1\}$ and the same
rational value at every position. In fact, for these games it is
$\mathrm{PosSLP}$-hard to decide whether this common value is $1/2$.
\end{theorem}

\lead{Proof ideas.}
To recover the values we play the two families against each other.
The resulting expected payoffs tend to the values. We compute their limits by
eliminating positions from a Markov chain, keeping just the leading
term of each transition probability.

For strategy recovery, suppose we know the value at every position. We
could then have Player~I choose an action distribution at each position
so as to maximize the guaranteed expected value of the next position.
The difficulty is that play may then stay forever among positions of
the same positive value, in which case the payoff is zero. We give
Player~I a small incentive to leave such a set. We can then order the
positions in the set and choose the incentives in that order. We use
the leading terms of the resulting local strategies.
The ordering procedure, together with the one-move equations, also
gives a polynomial-time test of a proposed vector of values.

The test lets us decide when we have approximated the values closely
enough to recover them exactly. We recover candidate algebraic values
at successively higher precisions and use the test to decide when to
stop. For reachability games, Peng also computes
stationary strategies at a prescribed accuracy~\cite[Theorem~1.2]{Peng}.
Recovering the exact values allows us to compute families that work for
all sufficiently small errors.

For \cref{thm:posslp} we start from a result of Asadi and
Chatterjee~\cite{AC}. In an acyclic reachability game it is
$\mathrm{PosSLP}$-hard to decide whether the value at a given position
is at least $1/2$. We construct a game with mean payoff by repeating
the same block of stages forever. At the start of each block Player~II
chooses whether the last payment will be $1/2$ or the outcome of the
reachability game played from the given position. All other payments
are $1/2$. Since Player~II minimizes, the value of the last payment is
the smaller of $1/2$ and the value at the given position. Thus every
position in the new game has value $1/2$ precisely on the yes instances.
On these instances the \emph{entire} value vector has a short description, so
an output-polynomial-time algorithm must finish in time polynomial in
the size of the game alone. If it takes longer, the value in the
reachability game must be below $1/2$.

\Needspace{10\baselineskip}
\lead{Formal verification.}
We have proved in Lean~4 that both players have monomial families with
the required guarantees and that $K$ is the least possible field of
coefficients for each player (\cref{thm:equiv}). We have also verified
the existence of a common RUR of degree $[K:\Q]$ for the values and the
coefficients (\cref{thm:game}).
For \cref{thm:posslp} we have verified the construction of the game,
its uniform value at every position, the short RUR on yes instances
and the correctness of the stopping rule. The bit complexity arguments
remain to be formalized.
The ancillary files contain the Lean sources and a guide to the proofs.

\lead{Organization of the paper.}
We prove \cref{thm:equiv} in two steps. In \cref{sec:inverse} we compute
the values from the strategies and in \cref{sec:forward} we recover the
strategies from the values. In \cref{sec:exact} we prove \cref{thm:game}
by showing how to compute both the values and the strategies from the game alone.
We prove \cref{thm:posslp} in \cref{sec:posslp}.
\Cref{sec:sharp,sec:trade} discuss the exponents needed in a monomial
family and how they affect the length of its description.

\section{Computing the values from the strategies}\label{sec:inverse}

When the players use their respective families against each other, the
expected payoff from $s$ lies in $[v_s-\eps,v_s+\eps]$. It suffices,
therefore, to take a limit. The expected payoff at $\eps=0$ may
differ from this limit, since some transition probabilities may vanish
at zero, creating a closed class of nonabsorbing positions.

We give some details about bit complexity, since the exponents can be
exponentially large. Throughout, the first term of a nonzero rational
function of a positive parameter $z$ means $b z^k$ when the function
divided by $z^k$ tends to $b\ne0$ as $z$ decreases to zero.

\subsection{Arithmetic with a common RUR}\label{sec:arith}

We first give the arithmetic estimates we need to bound the lengths
of the numbers produced during elimination. Given an
RUR, we factor its defining polynomial over $\Q$ and select the
irreducible factor of the indicated root $\theta$. We represent elements
of $\Q(\theta)$ in the power basis $1,\theta,\ldots,\theta^{d-1}$, where
$d=[\Q(\theta):\Q]$. We use standard polynomial-time
algorithms for rational polynomial factorization~\cite{LLL}, real
root isolation and sign determination~\cite[Chapter~10]{BPR}.
Conversion to the power basis uses polynomial division and the solution
of rational linear systems for inversion. Conversely, a polynomial
number of power basis expressions of polynomial length can be returned
in a common RUR by clearing denominators.

For a polynomial $P$ in any number of variables let $\|P\|_1$ be the sum
of the absolute values of its coefficients. This norm is submultiplicative.
An $r$ by $r$ determinant with integer polynomial entries of norm at most
$H$ therefore has norm at most $r!H^r$. In particular, if $r$, the degrees of
the entries in a root variable
$T$ and $\log(2+H)$ are polynomially bounded, then so are the
degree in $T$ and the logarithm of the norm of any nonzero determinant. The estimate
is independent of the degrees in any other variables. It applies also to
one coefficient in those other variables, considered as a polynomial in $T$.

We will also need to know how close a nonzero number in our field can be to
zero, given bounds on its representation. If $f$ is the primitive
irreducible polynomial of $\theta$, $a$ its leading coefficient, and
$P\in\Z[T]$ has degree $l$, then
\[
 |P(\sigma\theta)|\le \|P\|_1(1+\|f\|_1)^l
\]
for every embedding $\sigma$ of $\Q(\theta)$ into $\mathbb C$. When
$P(\theta)\ne0$, the absolute resultant
$|a|^l\prod_\sigma|P(\sigma\theta)|$ is at least one. Bounding the other
factors gives a lower bound for $|P(\theta)|$. The bit length of $f$
is polynomial in the given length by the usual factor bound. Indeed,
the coefficient norm of an integral factor of a univariate integer
polynomial of degree $d$ is at most $2^d$ times the norm of the
polynomial, by multiplicativity of Mahler measure.
Thus for quotients of such evaluations, upper bounds on degrees and
coefficient bit lengths give computable bounds $2^{-p}$ and $2^p$
on every nonzero absolute value, with $p$ polynomial in those bounds
and the RUR length. We may use the same $p$ for a whole collection of
determinants without listing them.

\subsection{Eliminating positions}

\begin{lemma}\label{lem:chain}
Given two stationary monomial families of mixed actions, we can compute
the limits of their expected payoffs against each other from every
position in polynomial time. The limits belong to the field generated
by the coefficients. Here we require only that the families specify
probability distributions for all sufficiently small positive $\eps$.
\end{lemma}

\begin{proof}
For sufficiently small positive $\eps$ the support of every mixed action
is fixed. Indeed, the probability assigned to the action getting the
balance has nonpositive coefficients at all positive powers. If its
constant term is zero, it must be identically zero. Otherwise its constant
term is positive. We can therefore find the directed graph of the resulting
Markov chain and compute the first terms of all its positive transition
probabilities. The first term of a sum of positive functions is given by
the least exponent and the sum of the coefficients at that exponent.
Products and quotients are equally simple.

Collapse each closed communicating class containing no absorbing position
to a sink of reward zero. The remaining nonsink positions are transient.
Keep a given transient starting position until last. To eliminate another
transient position $k$, replace the current transition probabilities
out of each surviving transient position $i$ by
\begin{equation}\label{eq:elim}
          P'_{ij}=P_{ij}+P_{ik}
                     \frac{P_{kj}}{\sum_{\ell\ne k}P_{k\ell}}
                      \qquad(j\ne k).
\end{equation}
The second term accounts for a visit to $k$ followed by any number of
self-loops before leaving $k$. Transience makes the denominator positive.
Writing it as a sum is important. Subtracting the first term of $P_{kk}$
from one could give zero even when the denominator is positive.

At the last position, divide the outgoing probabilities to the sinks by
their sum to get the absorption probabilities. For each nonzero ratio
the limit is its leading coefficient if the exponent is zero, and zero
otherwise, since the ratio is bounded. We can now multiply the limits by
the signed rewards and add. Repeat for each starting position. All sums
before this last step have nonnegative summands. In particular,
\eqref{eq:elim} only requires first terms, and all coefficients we obtain
belong to the field in the statement.

To bound the intermediate bit lengths, write $P$ again for the
\emph{original} transition matrix, after collapsing the closed classes.
After eliminating a set $E$ the entry from $i$ to $j$ is
\[
 P_{ij}+P_{iE}(I-P_{EE})^{-1}P_{Ej}
 =\frac{\det\begin{pmatrix}I-P_{EE}&-P_{Ej}\\ P_{iE}&P_{ij}\end{pmatrix}}
        {\det(I-P_{EE})}.
\]
Indeed, the second summand accounts for all paths with one or more
intermediate visits, all in $E$. The inverse exists by transience.

Use $T$ in place of $\theta$. In both determinants clear a common
integer denominator and the square of the common RUR denominator from
each row, retaining the extra factor for the last row. The original
transition probabilities are sums of products of two action probabilities
and a transition probability of the game. Thus after clearing, the
degrees in $T$ and the logarithms of the coefficient norms are polynomial
in the input length, including the two families. The degrees in $\eps$
have polynomial \emph{binary length}. By \cref{sec:arith} the same bounds
hold for the determinants. After setting $T=\theta$, the first nonzero
coefficients of numerator and denominator are therefore evaluations of
polynomials of polynomial bit length. Their quotient has polynomial
length in the power basis, as does the binary encoding of the difference
of their exponents. This bounds every stored first term. Each update sums at
most one term per position and otherwise uses
a constant number of field operations. Reducing the results
to the power basis after each update proves the time bound.
\end{proof}

Applying \cref{lem:chain} to the two families proves the converse
in \cref{thm:equiv}. To understand what is already determined by one
family, we recall a useful fact about replies.

\begin{lemma}\label{lem:reply}
Against a fixed stationary strategy, the other player has a pure
stationary best reply, simultaneously from all positions.
\end{lemma}
\begin{proof}
Pay zero before absorption and repeat the absorbing reward forever.
For the normalized discounted sum with weights $t(1-t)^j$, $j\ge0$,
$0<t<1$, the responding player faces a discounted Markov decision
process. An optimizing action at each position in the Bellman contraction
gives a pure stationary best reply. There are finitely many such policies,
so one is optimal along a sequence $t\downarrow0$. On every play the
discounted sum tends to the recursive payoff. Comparing the selected
reply with any fixed competing strategy and using bounded convergence
proves the lemma, as in~\cite[Lemma~3.1]{M}.
\end{proof}

\begin{corollary}\label{cor:single}
For either player, let $B$ be the length of any valid monomial family
for that player. Then $B_v\le\poly(L+B)$, and all the values belong
to the field generated by the coefficients of that family.
\end{corollary}
\begin{proof}
Fix a family for Player~I. For each $\eps$, a best reply holds the
payoff from $s$ between $v_s-\eps$ and $v_s$. By \cref{lem:reply} and
finiteness, one pure stationary reply works along a sequence
$\eps\downarrow0$ from all positions. This reply has a description
of length polynomial in $L$. Apply \cref{lem:chain} with this reply
as a constant family. Its limits have to be the values. The same
proof works for Player~II.
\end{proof}

We used only the existence of the reply in this argument. Finding it
by enumerating pure stationary strategies could take exponential time.

\section{Strategy recovery}\label{sec:forward}

We give the algorithm a vector $u$ of proposed values. If the vector is
correct, the algorithm will compute the two families. If the vector is
incorrect, the algorithm will detect this. In \cref{sec:exact} we use this
test to decide when to stop increasing
the precision of our approximations.

Extend $u$ to the absorbing positions by their rewards. Let $J$ be
the position after one move from $s$. In the matrix $U_s$,
the entry for an action pair is the expected value of $u_J$ when the
players choose that pair. We first check the one-move equations
\begin{equation}\label{eq:fixed}
             \val U_s=u_s\qquad(s\in S),
\end{equation}
where $\val$ denotes the value of a matrix game. Conditioning on the
first move shows that $v$ satisfies these equations. To see why
\eqref{eq:fixed} does not suffice, consider a game with just
one position, which always returns to itself. The value is zero, yet
every real number satisfies the equation.

\subsection{Ordering positions of equal value}

We describe the construction for Player~I, the row player. For Player~II
we interchange the players and negate the payoffs and the proposed
values. At a position with $u_s\le0$, Player~I will simply use a fixed
optimal row strategy in $U_s$. For positive values, the possibility of
playing forever at payoff zero requires more care.

Fix $a>0$ and consider a nonempty subset $H$ of the positions in $S$
with $u_s=a$. At $s\in H$ form the following matrix, depending on a
positive real parameter $z$. Its entries are
\begin{equation}\label{eq:bonus}
               M_s^H(z)=\E[u_J-a]+z\Pr(J\notin H).
\end{equation}
Thus we give Player~I a bonus of $z$ for leaving $H$. Equivalently,
we reduce the proposed values in $H$ by $z$ and measure the gain from
making one move at these reduced values. Absorption at reward $a$ also
counts as leaving $H$.

\begin{lemma}\label{lem:order}
If $u=v$, some $s\in H$ satisfies $\val M_s^H(z)>0$ for all sufficiently
small $z>0$.
\end{lemma}
\begin{proof}
Fix $0<z<a$. Suppose that all the matrix values are nonpositive.
Player~II uses a minimizing mixed action at each position of $H$ until
play leaves $H$. Assign $a-z$ to each position in $H$ and $v_j$ to
each position $j$ outside $H$. By \eqref{eq:bonus} the expected
assignment after a move in $H$ is at most $a-z$, whatever Player~I
does. The assignments stopped on exit form a bounded supermartingale.
Its limit is the value at exit if play leaves $H$, and $a-z$ otherwise.

On exit, Player~II can hold the expected payoff to at most the value
there plus $z/2$. On paths never leaving $H$ the payoff is zero, less
than $a-z$. Thus Player~II can hold the expected payoff from $H$ to
at most $a-z/2$, a contradiction. So for each $z$ some matrix has
positive value. Since $H$ is finite and each matrix value is nondecreasing
in $z$, one position works for every sufficiently small $z>0$.
\end{proof}

Initially let $H$ consist of all positions in $S$ of proposed value $a$.
Choose a position $s$ for which $\val M_s^H(z)>0$ for all sufficiently
small $z>0$, remove it from $H$, and repeat until $H$ is empty. Reject $u$
if at some step no position can be chosen. Repeat separately for each
positive $a$ occurring in $u$. For a fixed $a$, number the positions
$1,\ldots,h$ in order of removal
and write $H_i=\{i,\ldots,h\}$.
Thus at position $i$ we also give a bonus for moving to a position of
the same value with a smaller index.

A similar ordering occurs in the algorithm of de Alfaro, Henzinger and
Kupferman~\cite[Section~5.3]{AHK} for reaching a target with probability
arbitrarily close to one. They order the positions from which this is possible
and use different
scales for the action probabilities according to this order. We need to allow
moves between
positions of different values, and even of opposite signs.

\subsection{The local matrix games}

Consider $M_i(z)=M_i^{H_i}(z)$ at a position chosen by the procedure.
We now bound the exponents in the action probabilities and in the
guaranteed gain.

\begin{lemma}\label{lem:local}
For every chosen position $i$ there is a row strategy $x_i(z)$ whose
probabilities are rational functions of $z$ over $\Q(u_s:s\in S)$.
For all sufficiently small $z>0$ it guarantees at least $c z^{d_i}$
in $M_i(z)$, where $c>0$ can be chosen the same for all the positions.
Each probability is either identically zero or of the form
\[
                  b z^k(1+O(z)),\qquad b>0,\quad 0\le k\le d_i-1,
                  \qquad k\in\Z .
\]
\end{lemma}
\begin{proof}
We first express positivity of the value as a feasibility condition.
If a row
distribution guarantees a gain of $g>0$, dividing it by $g$ gives
nonnegative weights guaranteeing at least one. Thus $\val M_i(z)>0$
if and only if the following system has a solution in weights $w$
and slacks $s$.
\begin{equation}\label{eq:unit}
             M_i(z)^\top w-s=\one,\qquad w\ge0,\quad s\ge0.
\end{equation}
Indeed, dividing the weights by their sum gives a row strategy
guaranteeing at least the reciprocal of that sum.

For each choice of basis consider its determinant, the numerators
in Cramer's rule for all the basic variables and the sum of the
numerators for the weights. These are polynomials in $z$ over
$\Q(u_s:s\in S)$. There are finitely many of them, so they all have
constant sign on some interval $0<z\le z_*\le1$. Since $i$ was
chosen by the ordering procedure, we may take $z_*$ small enough
that $\val M_i(z_*)>0$. Choose a feasible basis at $z_*$. By the
sign condition it stays feasible throughout the interval.

Let $r$ be the number of columns of $M_i(z)^\top$ in this basis.
There are at most as many such columns as there are rows of
$M_i(z)$, and the basis has as many columns as $M_i(z)$ does.
Thus $r\le d_i$, and at most $r$ actions receive positive probability.
Write $Q$ for the determinant and $P_a$ for the numerator of $w_a$,
taking $P_a=0$ for a nonbasic weight. We have $\deg Q\le r$ since only the
$r$ action columns can depend on $z$, each affinely. For a basic
weight the corresponding column is replaced by $\one$ in Cramer's
rule. Thus $\deg P_a\le r-1$ whenever $P_a\ne0$.

Put $P=\sum_a P_a$. The row strategy $x_i(z)$ assigning probability $P_a/P$
to action $a$ guarantees a gain of at least $Q/P$. A nonzero probability has
order at least zero at $z=0$, since it is bounded, and at most
$r-1$, by the degree bound on $P_a$. Similarly, the positive function
$Q/P$ has order at most $r\le d_i$. Decreasing $z_*$ if necessary
and taking the minimum of the resulting positive constants over
the finitely many positions gives the claim.
\end{proof}

For the more general question of how to compute optimal strategies as
functions of a parameter in polynomial matrix games, see Chatterjee,
Oliu-Barton and Saona~\cite[Theorem~3]{COS}. We give the bit bounds needed for our
matrices, whose coefficients may be algebraic, in \cref{sec:bits}.

\subsection{Combining the local strategies}\label{sec:combine}

Assume that \eqref{eq:fixed} holds and that the ordering procedure
succeeds for Player~I. Choose an integer $A\ge1$ bounding the absolute
values of all entries of $u$, including the absorbing rewards.
We show how Player~I can guarantee at least $u_s-\eps/2$ from each
position $s$, for any sufficiently small $\eps>0$. We begin with the rational
functions of \cref{lem:local}.
We will replace them by monomials only after proving the guarantee.

Let $0<\eps\le1$. In each order choose positive numbers $z_i$ satisfying
\begin{equation}\label{eq:scale}
          z_i\le\kappa\eps,\qquad z_{i+1}\le\kappa z_i^{d_i}
                                 \quad (i<h),
\end{equation}
where $\kappa$ is a sufficiently small positive constant common to all
orders. The first inequality is to hold also at $i=h$. The second ensures that
the gain guaranteed at $i$ suffices to pay the
bonus at the next position in the order. But how do we pay a bonus for moving
to a position
of \emph{different} value? For this purpose we apply a strictly convex
function to the proposed
values at the nonabsorbing positions, lowering each of them slightly.

\begin{lemma}\label{lem:sub}
For sufficiently small $\kappa$, the stationary strategy using $x_i(z_i)$
at ordered positions and an optimal row strategy in $U_s$ elsewhere
guarantees at least $u_s-\eps/2$ from each $s$.
\end{lemma}
\begin{proof}
Use a common $z_*$ and $c$ as in \cref{lem:local}, taking both to be one
if there are no ordered positions. Choose
\[
  0<\kappa\le\min\{1/8,c/8,z_*\},\qquad
  2\kappa\le\frac{(u_j-u_i)^2}{4A^2}\quad\text{whenever }u_j\ne u_i.
\]
Here and below the possible successors include absorbing positions.
Put
\[
                 f(y)=y+\frac{\eps}{4A^2}(y^2-2A^2).
\]
On $[-A,A]$ we have $\eps/4\le y-f(y)\le\eps/2$ and
$1/2\le f'(y)\le3/2$. Assign the following numbers to the positions.
\[
 w_i=\begin{cases}
  f(u_i)+2\kappa z_i^{d_i} &\text{if $i$ is ordered},\\
  f(u_i) &\text{if $i\in S$ and $u_i\le0$},\\
  u_i &\text{if $i$ is absorbing}.
 \end{cases}
\]
In particular $w_i\ge u_i-\eps/2$. At an ordered position $i$ we claim
that every successor $j$ satisfies
\begin{equation}\label{eq:tangent}
 w_j\ge f(u_i)+ f'(u_i)
       \big(u_j-u_i+z_i\one_{\{j\notin H_i\}}\big).
\end{equation}
For $u_i\ne u_j$ the excess of $f(u_j)$ over the tangent is exactly
$\eps(u_j-u_i)^2/(4A^2)\ge2z_i$. At an earlier position of equal
value the addition to $f(u_j)$ is at least $2z_i$ by \eqref{eq:scale},
since the $z$'s decrease. At absorption we have at least $\eps/4$ to
spare. Each amount covers $f'(u_i)z_i$. Inside $H_i$ no bonus is due.

Taking expectations in \eqref{eq:tangent} against any column strategy
and using \cref{lem:local}, we get
\[
             \E[w_J]\ge f(u_i)+f'(u_i)c z_i^{d_i}>w_i.
\]
If $u_i\le0$ and $i\in S$, the chosen row law gives $\E[u_J]\ge u_i$.
Since $f$ is increasing and convex, $\E[w_J]\ge f(u_i)=w_i$.

Keep the play at the absorbing position after absorption. Against any
behavioral reply the successive assignments form a bounded
submartingale. For fixed $\eps$ and fixed choices in \eqref{eq:scale},
the expected increment at every ordered position is bounded below by
a common positive constant whenever there are such positions.
Summing the expected increments shows that the expected total number of
visits to ordered positions is finite. Thus on infinite unabsorbed play
the assignments are eventually nonpositive almost surely. On absorbed
play their limit is the payoff. The payoff therefore dominates the
limit superior almost surely. Boundedness and the reverse Fatou
inequality give expected payoff at least the initial assignment.
\end{proof}

\begin{corollary}[Testing a proposed vector]\label{cor:test}
A vector $u$ is the value vector if and only if it satisfies
\eqref{eq:fixed} and the ordering procedure succeeds for both players.
More generally, suppose $u$ and $w$ both satisfy \eqref{eq:fixed}.
If the procedure succeeds for Player~I with $u$ and for Player~II
with $w$, then $u\le w$ coordinatewise.
\end{corollary}
\begin{proof}
Necessity follows from \cref{lem:order}. For sufficiency, we could
apply \cref{lem:sub} to both players and let $\eps$ tend to zero.
We give a direct proof of the more general assertion. Comparing a
vector that passes both tests with $v$ in both orders then gives
sufficiency.

Suppose Player~I's ordering succeeds for $u$. For \emph{any} nonempty
set $H\subseteq S$ of positions with the same positive proposed value $a$,
some $s\in H$ satisfies $\val M_s^H(z)>0$ for all sufficiently small
$z>0$. Indeed, consider the first position of $H$ to be removed.
At that step the remaining set contains $H$. Replacing it by $H$
can only increase the bonus in each entry of the matrix.

Extend both vectors by the absorbing rewards. Suppose
$b=\max_j(u_j-w_j)>0$. Every position attaining this maximum is
nonabsorbing. Let $a$ be the largest $u_j$ among the maximizers
and let $H$ consist of the maximizers with $u_j=a$.

Suppose first that $a>0$. Lower $u$ on $H$ to $a-t^2$, leaving the
other entries unchanged. For all sufficiently small $t>0$ the
resulting vector is bounded above, coordinate by coordinate, by
\[
                    (1-t)w+b+t(a-b)-t^2,
\]
where the same constant is added at every position. On $H$ we have
equality. At any other maximizer the difference is
$t(a-u_j)-t^2>0$ for small $t$. Elsewhere the inequality is strict
already at $t=0$, and there are only finitely many positions.

At $s\in H$ the same affine transformation applies to every entry
of the one-move matrix for $w$. Since $1-t>0$ for small $t$, the
value of the transformed matrix is
\[
             (1-t)w_s+b+t(a-b)-t^2=a-t^2
\]
by \eqref{eq:fixed} for $w$. The one-move matrix for the lowered
vector therefore has value at most $a-t^2$. By \eqref{eq:bonus} this says that
$\val M_s^H(t^2)\le0$ for every $s\in H$, a contradiction.

Thus $u_j\le0$ at every maximizer, so $w_j=u_j-b<0$ there.
Interchange the players, negate the rewards and apply the same
argument to $-w,-u$. The maximizers are unchanged, and now the
first vector is positive at all of them. This gives the desired
contradiction.
\end{proof}

\subsection{Keeping the first terms}

At each ordered position reserve an action of largest limiting probability
to receive the balance. Replace every other positive probability by its
first term $b z_i^k$ and leave zero probabilities unchanged. Since the basic
strategy uses at most $d_i$ actions, the reserved action
has limiting probability at least $1/d_i$. The absolute change in the
probability of the reserved action is at most
the sum of the absolute changes in the other probabilities.
Consequently, after decreasing $z_*$ if necessary, the support is unchanged
and \emph{every} positive probability changes by relative error at most
$Cz_i$ for a common $C\ge1$.

The small gains proved in \cref{lem:sub} need not survive this replacement.
We therefore estimate how much the probability of reaching each
absorbing position changes. The following lemma bounds the relative errors in
these probabilities in
terms of the relative errors in the transition probabilities.

\begin{lemma}\label{lem:forest}
In a finite Markov chain with at most $N$ transient positions, keep
the support fixed and multiply each positive transition probability
by a factor in $[1-\eta,1+\eta]$, obtaining another Markov chain.
For $0\le\eta<1$, the probability of absorption at any given sink
changes by a factor between $1/R$ and $R$, where
\[
                   R=\left(\frac{1+\eta}{1-\eta}\right)^N.
\]
A zero probability stays zero.
\end{lemma}
\begin{proof}
Collapse other closed classes to sinks. Use the directed forest formula
for absorption probabilities~\cite[Lemma~3.2]{M}. For completeness, let
$Q$ be the transient submatrix. The row at $i$ of $I-Q$ is the sum
of $P_{ij}(e_i-e_j)^\top$ over successors $j$, with $e_j=0$ at sinks.
Expanding the determinant by rows selects one outgoing edge at every
transient position. A directed cycle gives dependent rows. In the absence
of a cycle the determinant of the selected differences is one, by ordering
the vertices towards the sinks. The denominator is therefore the positive
sum of the products of edge probabilities over these forests.

For the numerator replace the starting position's column by the
probabilities of moving directly to the given sink. Expand in the same
way, using in the replacement column the indicator that the selected
edge leads directly to that sink. A cycle still gives dependent rows.
For a forest, Cramer's rule in the deterministic chain of selected
edges gives one if the start leads to the given sink and zero otherwise.
Thus the numerator is a sum over a subset of the same forests.
Each product has at most $N$ factors, proving the bounds.
\end{proof}

Take $\kappa$ small enough also to have $C\kappa\le1/(16AN)$.
Fix a pure stationary reply. From each nonabsorbing position, the probability
of a transition to a
given successor is a nonnegative linear combination of the action
probabilities. Hence every positive transition probability changes by
relative error at most $\eta=\eps/(16AN)$, and the closed classes are
unchanged. Collapse the nonabsorbing closed classes to a sink of reward zero. For
the factor $R$ in \cref{lem:forest} we obtain
\[
       R\le \exp(4N\eta)\le1+8N\eta .
\]
Multiplying the change in each absorption probability by the
corresponding reward and summing, we see that the expected payoff
changes by at most $A(R-1)\le\eps/2$ in absolute value, even for rewards
of both signs.
By \cref{lem:reply}, the modified strategy has a pure stationary best
reply. Applying the estimate to this reply and using \cref{lem:sub}, we obtain
the required $\eps$-guarantee.

\subsection{Computing the local data}\label{sec:bits}

We now show how to carry out the test in \cref{cor:test} and compute the
local strategies in time polynomial in $L$ and the length of the RUR of
$u$. This includes the choice of a small enough
$\kappa$. We explain two steps of the computation. We must choose a test point
$z_*$ before
knowing which bases we will use, and we must solve linear programs with
algebraic entries.

\lead{Choosing the test point.}
Represent the entries of all matrices in \eqref{eq:bonus} by affine
polynomials in $z$ with coefficients in the power basis. A common
integer denominator of polynomial bit length suffices for all of them,
since the only dependence on $H$ is through sums of probabilities
from a row of the transition table. After clearing this denominator, we can
compute polynomial bounds on the
degrees in the root variable and the logarithms of the coefficient
norms. The determinant estimate of \cref{sec:arith} applies to the
basis determinants and all the numerators in Cramer's rule for
\eqref{eq:unit}, including those for the slacks. The normalization
polynomial $P$ is a sum of at most $d_i$ such numerators.
Thus we obtain a degree bound $l\ge1$ in $z$ and bounds
$2^{-p},2^p$ on the absolute values of all nonzero coefficients in $z$,
with $l,p$ polynomial. Include the entries of the extended vector $u$
and their pairwise differences in the bounds on nonzero absolute
values. We may then take $A=2^p$.

For $0<z\le1$ and any nonzero polynomial in this list, the absolute
value of the tail after its first term is at most $l2^{2p}z$ times the
absolute value of that term. Choose a positive dyadic $z_*\le1$ making this
bound at most $1/8$. The sign of each polynomial at $z_*$ is then its
sign throughout $0<z\le z_*$. In particular, a basis of
\eqref{eq:unit} is feasible at any one point of this interval if and
only if it is feasible throughout. At each step of the ordering
procedure we therefore test \eqref{eq:unit} at $z_*$ for the remaining
positions. Choose a position for which the system is feasible and keep
a feasible basis. If there is no such position, reject $u$. We test at
most $N^2$ systems per player.

For a quotient of two nonzero polynomials in the list, the leading
coefficient has modulus at least $2^{-2p}$. Replacing the quotient by
its first term gives relative error at most $4l2^{2p}z$, whether we
measure the error relative to the quotient or to its first term. Thus we may
take $c=2^{-2p-1}$ in \cref{lem:local}.
The probability of the reserved action before replacement is at least
$1/(2d_i)$. Summing the absolute errors in the other probabilities and dividing by
the probability of the reserved action, we see that $C=8m l2^{2p}$
suffices. Using the inequalities in \cref{sec:combine} and the bound on $C\kappa$,
we can now take $\kappa$ to be a negative power of two with polynomial
bit length. Compute each selected determinant by
interpolation in $z$ and extract the first terms by exact arithmetic.

\lead{Solving the linear programs.}
We need a feasible basis for \eqref{eq:unit} at $z_*$.
We also have to check \eqref{eq:fixed}. By the minimax theorem the
equation at $s$ holds if and only if there are probability vectors
$x,y$ satisfying
\[
           U_s^\top x\ge u_s\one,\qquad U_s y\le u_s\one .
\]
This test also gives the fixed optimal strategies we need at
positions of nonpositive proposed value. Introducing slacks, we
are left in both cases with a system $B x=b$, $x\ge0$, over the
ordered field specified by the RUR.

We first test feasibility. If the system is feasible, try setting each variable in turn to zero, keeping the constraint
whenever the system remains feasible. In any solution of the final
system the columns corresponding to positive variables are linearly
independent. Otherwise we could move along a linear dependence,
choosing the direction so that some positive variable decreases,
until one more variable becomes zero. We could then have set that
variable to zero when we tried it. After discarding redundant
equations, extend the independent columns to a basis and compute
the solution by linear algebra.

To implement the tests, we first put a common upper bound on the
variables. Indeed, whenever the system has a solution with specified
variables set to zero, it has such a solution with independent
columns on its support, by the same argument. By Cramer's rule
and \cref{sec:arith} we can compute an integer $R$ of polynomial bit
length bounding every coordinate of every such basic solution.
The same determinant estimates work for all choices of columns.
Thus restricting the tests to the box $0\le x_j\le R$ preserves
feasibility.

On this box, keeping the specified variables zero, minimize
$\max_i |(Bx-b)_i|$. The minimum is zero exactly
when the system is feasible. Introducing a variable for the maximum
gives a linear program with an optimal vertex. By Cramer's rule and
\cref{sec:arith}, a positive minimum is at least $2^{-q}$ for a
computable polynomially bounded integer $q$. Approximate the affine
residuals uniformly on the box to error below $2^{-q-2}$ by rational
affine functions. Polynomial precision suffices since $R$ has
polynomial bit length. The minimum changes by at most this error.
Solve the resulting rational linear program and accept the system
as feasible exactly when the minimum is less than $2^{-q-1}$.

\subsection{Two choices of the parameters}\label{sec:scales}

It remains to make each $z_i$ a monomial in $\eps$. For one order put
$P_i=\prod_{j<i}d_j$, so $P_1=1$. The simplest choice satisfying
\eqref{eq:scale} is
\begin{equation}\label{eq:simple}
                 z_1=\kappa\eps,\qquad z_{i+1}=\kappa z_i^{d_i}.
\end{equation}
The exponent of $\eps$ in $z_i$ is $P_i$, which we can write in
binary using at most $1+\log_2 D$ bits. The difficulty lies in the
coefficient. For instance, if all $d_i$ equal two, then
$z_i=\kappa^{2^i-1}\eps^{2^{i-1}}$. Even when $\kappa$ is a fixed
negative power of two, writing the denominator of $\kappa^{2^i-1}$
in binary takes exponentially many bits.

For the polynomial-time conversion we therefore allow larger exponents
of $\eps$ to keep the exponents of $\kappa$ small. Write
\[
      P_i=m h_i+r_i,\qquad 1\le r_i\le m,\qquad q_i=P_i+h_i.
\]
Use the positive remainder, so that a multiple of $m$ has remainder
$m$. Set
\begin{equation}\label{eq:compact}
      z_i=\kappa^{i r_i}\eps^{q_i},\qquad \eps_0=\kappa^{Nm}.
\end{equation}
Since $i r_i\ge1$ and $q_i\ge1$, we have $z_i\le\kappa\eps$ for
$0<\eps\le\eps_0$.
For $i<h$, write $d_i r_i=mt+r_{i+1}$, so $t\ge0$ and $q_{i+1}=d_i
q_i+t$. Then
\[
 \frac{z_{i+1}}{\kappa z_i^{d_i}}
       =\kappa^{r_{i+1}-1-i m t}\eps^t
       \le\kappa^{r_{i+1}-1+(N-i)mt}\le1 .
\]
This verifies the other inequality in \eqref{eq:scale}. To bound the exponents, note that
\[
       d_iP_i-(d_i-1)q_i=(m-d_i+1)h_i+r_i\ge1.
\]
Every exponent at $i$ is at most $(d_i-1)q_i$, hence strictly less
than $d_iP_i$. In particular, every exponent at $i$ is smaller than the product of the
$d_j$ over all positions of the same nonzero value. If all nonzero
values are distinct, no exponent exceeds $m-1$, however large $N$ is.

The exponent of $\kappa$ in any output coefficient is at most $Nm^2$.
Thus all coefficients, the binary exponents and the dyadic endpoint have
polynomial length and can be found in polynomial time. We may use the
same endpoint for both players. Every coefficient was obtained using
field operations on the values and rational numbers. Together with
\cref{cor:single}, this completes the proof of \cref{thm:equiv}.

\section{Solving the game from scratch}\label{sec:exact}

Suppose the values are rational numbers with short numerators and
denominators. With enough bits of accuracy, we can recover these
numbers by continued fractions. How do we know when we have enough
bits? We test the proposed vector using \cref{cor:test}.
We now extend this procedure to algebraic values.
There is one additional difficulty. We need an RUR for the whole vector, so we
must recover the values in a common field. Even if every value is quadratic,
the degree of the field they generate could be as small as two or as large as
$2^N$.

We use the polynomial-time approximation theorem of
Asadi et al.~\cite[Theorem~1.1(2)]{ACIT}, also obtained by
Peng~\cite[Theorem~1.1]{Peng}. Given a positive integer $b$, we can
approximate all values to absolute error $2^{-b}$ in time polynomial in
$L+b$. Indeed, pay zero before absorption and repeat the absorbing
reward forever. The limit of the averages of these rewards is exactly
the recursive payoff on every play. Let $A$ be the maximum of one
and the absolute values of the absorbing rewards. Apply the affine
transformation $y\mapsto(y+A)/(2A)$ to \emph{all} stage rewards, including the zeros,
to put them in $[0,1]$. Undoing the transformation costs only
$\lceil\log_2(2A)\rceil$ extra bits of precision. If common action sets
are required, duplicate actions.

We first bound the degrees and coefficient sizes of the polynomials we need to recover.
Hansen et al.~\cite{HKLMT} and Oliu-Barton~\cite{OB} gave earlier
algorithms for computing exact values. In particular, Oliu-Barton's algorithm
for one value runs in time polynomial in the input length and the numbers of
pure stationary strategies of the two players. To obtain a bound in terms of
the product $D$ of the \emph{local} minima, we adapt an argument of Attia and
Oliu-Barton~\cite[Proposition~3.2.1]{AO} concerning the rank of a matrix
depending on one value. To deal with all positions at once, we apply the
argument to an arbitrary integer linear combination of the values.

\subsection{The degree of the field generated by the values}

\begin{lemma}\label{lem:form}
For every $a\in\Z^N$, $a^\top v$ is algebraic of degree at most $D$.
The coefficient bit lengths of its primitive minimal polynomial
are bounded by a computable polynomial in $L,D$ and
$\log(2+\|a\|_1)$.
\end{lemma}
\begin{proof}
Include the absorbing positions, with one action per player, and
extend $a$ by zeros. Write $n$ for the resulting number of positions.
Let $w=w(t)$ be the vector of values for the normalized discounted
sum with weights $t(1-t)^j$, $j\ge0$, of the untransformed stage
rewards, where $0<t<1$. Then $w(t)\to v$, extended by the absorbing
rewards. Indeed, fix a stationary $\eps$-optimal strategy in the
recursive game. Against this strategy an optimal discounted reply can
always be chosen pure stationary. The discounted payoffs against this
finite set of replies converge to the respective recursive payoffs.
This bounds the limit inferior from below by $v-\eps\one$ for Player~I
and the limit superior from above by $v+\eps\one$ for Player~II.

Write $r_s$ for the stage reward at $s$ and $P_s$ for the transition
row corresponding to an action pair there. The discounted equations
say that the matrix with entries
\[
                        t r_s+(1-t)P_s w-w_s
\]
has value zero at each $s$. These equations follow from the contraction
of the discounted one-move operator, whose fixed point each player can
guarantee by playing optimally in the local matrices. Choose basic
optimal strategies for both players in each of these matrices.
As in \cref{lem:local}, each support has size at most $d_s$, taking
$d_s=1$ at absorption.

Index the rows and columns of an array by the pure stationary strategies
using only the chosen supports. Each dimension is at most $D$. For a
cell let $P$ and $r$ be the resulting transition matrix and reward vector.
In this cell of an array $\Delta_0$ put the determinant of
$C=I-(1-t)P$, and in the same cell of $\Delta_j$ put the determinant
with column $j$ of $C$ replaced by $tr$. The entries of $\Delta_0$
are positive, since $C$ is invertible for $0<t\le1$ and is the identity
at $t=1$. Consider the matrix
\[
                 W(t,Z)=\sum_{j=1}^n a_j\Delta_j-Z\Delta_0.
\]
At $Z_0=a^\top w$ it has a left null vector $x^\top$ and a right
null vector $y$, where $x,y$ are the product distributions of the
chosen local strategies over pure stationary strategies.

To see this, $\Delta_j-w_j\Delta_0$ is obtained by using replacement
column $tr-Cw$, by linearity in that column. Fix a supported pure
stationary strategy of Player~II and average over Player~I's choices.
Independence across positions and multilinearity of the determinant
allow us to average its rows separately. In the replacement column each
average is zero, since every column in the support of an optimal column
strategy gives exactly the value against an optimal row strategy.
This proves the assertion for $x$, and the other assertion is symmetric.

Let $h$ be the rank of $W(t,Z_0)$ and choose an invertible submatrix
of order $h$, allowing the empty matrix with determinant one. Take the
same rows and columns of $W(t,Z)$ and adjoin the row and column
obtained by taking linear combinations with weights $x$ and $y$.
More explicitly, if $R$ and $B$ select the rows and columns, take
\[
             \begin{pmatrix} R\\ x^\top\end{pmatrix}
                  W(t,Z)\begin{pmatrix}B& y\end{pmatrix}.
\]
At $Z_0$ the last row and column vanish. With $x,y$ held fixed,
the derivative of this determinant in $Z$ at $Z_0$ equals
\[
             -x^\top\Delta_0 y\ \det(RW(t,Z_0)B)\ne0.
\]
Expanding in the last row and column therefore gives at least one
ordinary minor of order $h+1$ which is nonzero as a polynomial in $Z$.
All such minors vanish at $Z_0$.

Along a sequence $t\downarrow0$ we can use the same pure indices and
the same ordinary minor, since there are finitely many choices. This
minor is a nonzero polynomial in $t,Z$ with rational coefficients.
Divide by the largest power of $t$ that divides it and set $t=0$.
We obtain a nonzero polynomial of degree at most $D$ vanishing at
$a^\top v$.

For the coefficient estimate let $Q$ be a common positive denominator
of the game data and $H$ a bound on $Q$ and the absolute cleared
numerators, with $\log(2H)=O(L)$. Multiplying a cell determinant by
$Q^n$ gives an integer polynomial of norm at most $n!(3H)^n$.
For a cleared minor of order $k\le D$ we thus have the norm bound
\[
                 k!\big[(1+\|a\|_1)n!(3H)^n\big]^k .
\]
Taking the first nonzero coefficient in $t$ cannot increase this
bound. The factor bound in \cref{sec:arith} completes the proof.
\end{proof}

Applying \cref{lem:form} to the coordinate vectors shows that $K$ is
a number field. Let $d=[K:\Q]$. Given any integer $b\ge d$, we claim
that at least one of the numbers
\begin{equation}\label{eq:generators}
      \theta_c=\sum_{j=1}^N c^{j-1}v_j,\qquad
      1\le c\le 1+(N-1)(b-1),\quad c\in\Z,
\end{equation}
generates $K$ over $\Q$.

Indeed, consider the $d-1$ embeddings $\sigma:K\to\mathbb C$ other
than the inclusion. For each of them,
\[
                 \sum_{j=1}^N (v_j-\sigma(v_j))X^{j-1}
\]
is a nonzero polynomial, since the $v_j$ generate $K$. Thus at most
$N-1$ integers $c$ satisfy $\sigma(\theta_c)=\theta_c$ for this
embedding. We can therefore choose $c$ in \eqref{eq:generators} so
that only the inclusion fixes $\theta_c$. If $\Q(\theta_c)$ were a
proper subfield of $K$, its inclusion in $\mathbb C$ would extend to
at least two embeddings of $K$ by separability. This proves the claim.
Applying \cref{lem:form} to such a generator gives $d\le D$.

\subsection{Recovering all the coordinates}\label{sec:recover}

First suppose we use $b=D$. We use \cref{lem:form} to bound the coefficients
of the minimal polynomials we recover. The number of linear combinations we
use is polynomial in $L$ and $D$. Given bounds on the degree and the bit
lengths of the coefficients, the algorithm of Kannan, Lenstra and
Lov\'asz~\cite[Theorem~1.19]{KLL} recovers the minimal polynomial in
polynomial time from an approximation of sufficient precision. Polynomially
many bits suffice. For a form with weight vector $a$
we ask the approximation algorithm for an extra
$\lceil\log_2(1+\|a\|_1)\rceil$ bits per coordinate before taking the
linear combination. All weights used below have bit length
$O(N\log(2+Nb))$.

Recover the minimal polynomials of the numbers in \eqref{eq:generators}.
Choose any $c$ for which the degree is largest. Since the list
contains a generator, this degree is $d$ and $\Q(\theta_c)=K$.
Write $\theta=\theta_c$ and let $f$ be its monic minimal polynomial.
Select the real root $\theta$ by further approximation and real root
isolation. Polynomial precision suffices by the usual univariate
root separation bound~\cite[Chapter~10]{BPR}.

We must still express each $v_i$ in terms of this particular $\theta$.
For this purpose consider the polynomial
\[
          H_i(X,T)=\prod_{\sigma:K\hookrightarrow\mathbb C}
                    (X-\sigma\theta-T\sigma v_i).
\]
Its coefficients are rational, since as a polynomial in $X$ it is the
characteristic polynomial of multiplication by $\theta+T v_i$ on $K(T)$ over
$\Q(T)$. Its degree in $T$
is at most $d$. For $k=0,\ldots,d$, recover the monic minimal polynomial
of $\theta+k v_i$. If its degree is $e$, raise it to the power $d/e$
to obtain $H_i(X,k)$. The degree can drop when $\theta+k v_i$ generates a
proper subfield of $K$.
Each embedding of $\Q(\theta+k v_i)$ extends to exactly $d/e$ embeddings of $K$.

Interpolate in $T$ to obtain $H_i$. Since $\theta$ generates $K$, only the
factor for the identity embedding vanishes at $(X,T)=(\theta,0)$.
Differentiating gives
\[
                      v_i=-\frac{\partial_T H_i(\theta,0)}{f'(\theta)}.
\]
We obtain the integer defining polynomial by clearing denominators in $f$. For
the common denominator of the coordinates we use $f'$. Powering uses at most
$d$ factors and
the interpolation nodes are the integers from zero to $d$, so all
bit lengths are polynomial in $L,D$. In particular, $B_v\le\poly(L,D)$.
We used the arrays in \cref{lem:form} to bound the degrees and coefficient sizes. We
never compute them.

\subsection{Knowing when to stop}\label{sec:stop}

The bound $D$ can be exponential in $N$ even when all the values are rational.
We now show how to take advantage of a short RUR of the value vector
without knowing its length in advance.

Try $b=1,2,4,\ldots$ as a bound for $B_v$. If $b\ge B_v$, then $d\le b$,
and we can bound the coefficient bit lengths needed for reconstruction
by a polynomial in $b$ and $L$. To see this, let $\alpha$ be the root
specified by a shortest RUR of $v$. Write the linear form to be recovered as
$P(\alpha)/G(\alpha)$ in this representation. Let $F_0$ be the primitive
irreducible
polynomial of $\alpha$. Clear denominators in $P$ and $G$ by multiplying both
by the same positive integer. Then
\[
                 \operatorname{Res}_T(F_0(T),G(T)X-P(T))
\]
is a nonzero polynomial having the linear form as a root, since
$G(\alpha)\ne0$. The degrees and coefficient bit lengths of $P$ and $G$ are
polynomially bounded in $b$ and the bit lengths of the weights. By the factor
bound the same holds for $F_0$. Expanding the Sylvester determinant and
applying the factor bound once more gives the required estimates without
knowing the RUR.

Run the reconstruction of \cref{sec:recover} with these bounds, limiting
each trial to its polynomial time budget for that $b$. The bounds used
to set this budget come from the determinant estimates and the
polynomial-time algorithms just described. A trial with an insufficient
budget may fail or return an incorrect vector. Discard malformed outputs.
Check that
the defining polynomial is irreducible, that the interval isolates a real root
and that the denominator is nonzero at this root.
Check also that the selected root is the prescribed linear combination
of the proposed coordinates, so it generates their field. Finally apply
\cref{cor:test}, implemented as in \cref{sec:bits}. Accept only if every
test passes.

Acceptance gives the true vector even at an early trial, and the first
trial with $b\ge B_v$ suffices for success. Since we double $b$ after each
unsuccessful trial, the total time is polynomial in $L+B_v$. As
$B_v\le\poly(L,D)$, it is also polynomial in $L$ and $D$. Applying
\cref{thm:equiv} with
\eqref{eq:compact} gives the two families over the same field. We can write all the coordinates with a common denominator in polynomial time.
By \cref{cor:single} the time is polynomial in $L$ and the length of any valid
family for either player alone. This proves \cref{thm:game}.

\subsection{The bound on the field degree is tight}

We now give an example in which even a family for one player alone requires a
common RUR of large degree. Hansen et al.~\cite[Theorem~29
in the extended version]{HKLMT} obtain a single value of degree $m^N$
in a Shapley game with $N+1$ positions. Here we need only an example in which
the values together generate a field of degree $D$. We can arrange that play
never moves from one nonabsorbing position to another.

\begin{proposition}\label{prop:degree}
For any positive integers $d_1,\ldots,d_N$ there is a reachability
game with $d_s$ actions per player at $s$ for which every common RUR
of a valid family for either player has degree at least $D$.
\end{proposition}
\begin{proof}
For each $s$ let $p_s$ be a prime to be chosen below. At $s$ each
player chooses a number from 1 to $d_s$. Equal numbers win for Player~I,
a larger number for Player~I loses, and a smaller number for Player~I
loses with probability $1/p_s$ and otherwise repeats $s$. Winning pays
one and losing pays zero.

Put $\alpha_s=p_s^{-1/d_s}$. We claim that
\[
 v_s=\frac{1-\alpha_s}{1-1/p_s}
     =\frac{1}{1+\alpha_s+\cdots+\alpha_s^{d_s-1}} .
\]
Indeed, at this proposed value the continuation matrix has ones on the
diagonal, $1-\alpha_s$ above it and zeros below it. Row probabilities
proportional to $1,\alpha_s,\ldots,\alpha_s^{d_s-1}$ equalize the
columns at the proposed value. The reversed probabilities equalize
the rows. The one-move operator is a contraction with factor at most
$1-1/p_s$, so this is the value.

Since $\alpha_s=1-(1-1/p_s)v_s$, the value field
$K$ is precisely the field generated by the radicals $p_s^{1/d_s}$.
We now choose the primes successively. Having chosen $p_1,\ldots,p_{s-1}$,
let $E$ be the field generated over $\Q$ by the preceding radicals,
with $E=\Q$ for $s=1$. Choose $p_s$ larger than the preceding primes
and the absolute value of the discriminant of $E$. Then $p_s$ is
unramified in $E$. At any prime of $E$ above $p_s$ the valuation
of $p_s$ is therefore one, so $X^{d_s}-p_s$ is Eisenstein at that
prime. Adjoining $p_s^{1/d_s}$ to $E$ multiplies the degree over
$\Q$ by $d_s$. Hence $[K:\Q]=D$.

By \cref{cor:single}, the field generated by the root of any common
RUR of a valid family for either player contains $K$. The defining
polynomial of the RUR must therefore have degree at least $D$.
\end{proof}

\section{The PosSLP obstacle for games with mean payoff}\label{sec:posslp}

\begin{proof}[Proof of \cref{thm:posslp}]
Suppose we can compute the value vector of a stochastic game with mean
payoff in time polynomial in the size of the game and the length of a
shortest dense RUR of the vector. We show how to use this algorithm
to solve a $\mathrm{PosSLP}$-hard decision problem in polynomial time.

Asadi and Chatterjee~\cite[Theorem~4.1 and Section~8.1]{AC} showed that
it is $\mathrm{PosSLP}$-hard to decide whether the value $q$ at a
specified starting position of an acyclic reachability game is at least
$1/2$. Their games have deterministic transitions and two actions per
player. These games are themselves recursive. The hardness result is
consistent with \cref{thm:game}, since even when $q\ge1/2$, the values
at other positions may require very long descriptions.

We turn such a game into a game with mean payoff in which $q\ge1/2$
if and only if \emph{every} position has value $1/2$. Let $n$ be the
number of nonabsorbing positions. Play proceeds in blocks of $H=n+2$
stages. At the first stage of a block Player~II decides whether to play
the reachability game or to fix the last payment at $1/2$.
We allow $n$ stages for playing the game, which suffice by acyclicity.
If play ends early, we retain the outcome until the last stage of the
block. The same waiting rule applies to the sure payoff.

The stage payoff is $1/2$ except at the last stage of the block.
At that stage Player~I receives the outcome of the game ($0$ or $1$)
or the sure $1/2$, and play returns to the initial position. We give
each player two actions throughout, duplicating actions when necessary.
Keeping track of the stage and the current position or outcome takes
$O(n^2)$ positions. The table can be written down in polynomial time.

By backward induction, the value of the last payment, as seen from the
start of a block, is $\min(q,1/2)$. Thus the value per stage is
\[
             \frac12+\frac{\min(q,1/2)-1/2}{H}.
\]
Indeed, each player can use an optimal strategy for a single block
in every block. Whatever the history at the start of a block, Player~I
then guarantees an expected last payment of at least $\min(q,1/2)$ and
Player~II one of at most $\min(q,1/2)$. The first and last partial blocks
have vanishing weight. Thus the same strategies give the stated guarantees
to within any $\eps>0$ for all sufficiently long horizons, from every
position. In particular, the displayed number is the uniform value. It is rational since backward
induction in the acyclic game involves only rational matrix games.

The value is the same if we take the payoff to be the lower limit of
the averages and optimize its expectation. To see this, subtract from each last payment its
conditional expectation given the history at the start of the block.
The differences are bounded by one and pairwise orthogonal, so the
second moment of the sum of the first $k$ differences is at most $k$.
By Chebyshev's inequality and the Borel--Cantelli lemma their averages
tend to zero almost surely along the squares, hence by boundedness
along the whole sequence.

Thus $q\ge1/2$ precisely when all positions have value $1/2$.
On these yes instances a single linear defining polynomial and constant
coordinate polynomials suffice, so the shortest RUR has length at most
linear in the number of positions. Run the hypothetical algorithm for
the polynomial number of steps guaranteed to suffice on all yes
instances. If it has not finished by then, we know that $q<1/2$. Otherwise
test whether each polynomial $2G_i-G_0$ vanishes at the selected root.
This takes polynomial time in the length of the returned RUR
(\cref{sec:arith}), which is at most the number of steps allowed.
\end{proof}

\section{Acknowledgment}

I used OpenAI Codex with GPT-6.3-Astra extensively in developing the arguments, checking
proofs, writing the Lean formalization, carrying out computational
experiments, reviewing the literature and drafting and editing this paper.

\clearpage
\normalsize
\appendix
\numberwithin{theorem}{section}
\renewcommand{\theHtheorem}{\thesection.\arabic{theorem}}
\section{A sharp bound on the exponents and its cost}\label{sec:sharp}

The algorithm of \cref{thm:game} returns monomial families with exponents
at most $D-1$. How small can we make the largest exponent if we allow
longer descriptions? As in the description of a family in Section~1,
we count only exponents $k_a$ for which $c_a>0$ and omit the action
getting the balance.

\begin{theorem}[Largest exponent]\label{thm:exp}
Fix integers $N\ge1$ and $m\ge2$.
For every finite rational recursive game with $N$ nonabsorbing positions
and $m$ actions per player at each of them, there is a near-optimal pair
of monomial families in which every exponent is at most
\[
                            (m-1)m^{N-1}.
\]
Such a pair can be computed in time polynomial in $L$ and $m^N$.

For every such $N$ and $m$ there is a game with these parameters in
which \emph{every} near-optimal monomial family for Player~I has an
exponent at least $(m-1)m^{N-1}$.

For $m=2$ there are games with all nonabsorbing positions of value one
in which every near-optimal pair satisfying the upper bound requires
a description of length $2^{\Omega(N)}$.
\end{theorem}

For earlier bounds on the exponents see Frederiksen~\cite[Corollary~5.4]{F}
for deterministic reachability games and \cite[Section~3]{M}
for recursive games. The upper bound in \cref{thm:exp} allows stochastic
transitions and rewards of either sign. We have verified in Lean both
the sharp bound on the exponents and the exponential lower bound on
the length of a description.

\lead{The upper bound.}
Use the first choice of parameters in \cref{sec:scales}, given
by \eqref{eq:simple}, with $\eps_0=1$. The exponent of $\eps$ in
$z_i$ is $P_i=\prod_{j<i}d_j$. Since $k\le d_i-1$ in \cref{lem:local},
every exponent at position $i$ is at most
\begin{equation}\label{eq:sharpupper}
        (d_i-1)P_i\le (1-1/m)D\le(m-1)m^{N-1}.
\end{equation}
Indeed, $d_iP_i\le D$ and $d_i\le m$. The exponent of $\kappa$ in
$z_i$ is at most $iP_i$ by induction. Thus, given the values, we can
compute the families in time polynomial in $L$, the length of the
supplied RUR and $D$. Starting from the game alone, we first compute
the values by \cref{thm:game}. Since $D=m^N$ for the games in
\cref{thm:exp}, the total time is polynomial in $L$ and $m^N$.

\lead{The lower bound.}
We use Generalized Purgatory, introduced for two actions by Hansen,
Kouck\'y and Miltersen~\cite{HKM} and extended to $m$ actions by Hansen,
Ibsen-Jensen and Miltersen~\cite{HIM}.

Suppose $m\ge2$. The nonabsorbing positions of Generalized Purgatory
are $1,\ldots,N$. Starting at 1, Player~I tries to reach $N+1$.
At each move Player~II hides a number from 1 to $m$ and Player~I
simultaneously guesses such a number. If the guess is too high, Player~I loses
immediately. A guess that is too low sends play back to 1. A correct
guess advances play from $i$ to $i+1$. We modify the rule for a correct guess.
Fix a rational number $p$ with $0<p\le1$. On a correct guess play advances to
$i+1$ with probability $p$ and returns to 1 otherwise. The usual game has
$p=1$.
The payoff is one for reaching $N+1$ and zero otherwise.

All nonabsorbing positions have value one. Indeed, suppose the value
$b$ at 1 were below one. Whenever $v_{i+1}>b$, the matrix at $i$
has diagonal entries strictly exceeding $b$, entries equal to $b$
above the diagonal and zeros below it. Against column $j$, row $j$ gives more
than $b$, and only rows of index greater than $j$ can give less than $b$. Thus
probabilities proportional to
$1,t,\ldots,t^{m-1}$ for sufficiently small $t>0$ secure strictly
more than $b$ against every column. Backward induction from $v_{N+1}=1$ now
gives $v_1>b$, a contradiction. Now $v_1=1$. Considering guess 1 in the
one-move game and reasoning backwards from $N+1$, we obtain $v_i=1$ at every
nonabsorbing position.

\begin{lemma}\label{lem:lower}
Fix $0<\eps<1$. If a stationary strategy of Player~I guarantees at
least $1-\eps$ from position 1, its probability $x_{1m}$ of guessing
$m$ there satisfies
\[
     0<x_{1m}\le p^{m^N-1}
         \left(\frac{\eps}{1-\eps}\right)^{(m-1)m^{N-1}} .
\]
\end{lemma}
\begin{proof}
Write $x_{ij}$ for the probability of guessing $j$ at $i$ and $w_i$
for the worst expected payoff of this strategy from $i$. Put
$w_{N+1}=1$, $b=w_1\ge1-\eps$ and $\Delta_i=(w_i-b)/b$.
Every $x_{im}$ is positive since otherwise always hiding $m$ prevents
a win from 1. Player~II can hide $j$ on the first move and then
minimize. Measuring the result relative to a return to 1 gives
\begin{equation}\label{eq:columns}
       \Delta_i+\sum_{k>j}x_{ik}\le p x_{ij}\Delta_{i+1}.
\end{equation}
Starting with $\Delta_1=0$ and using $j=m$ shows successively that
all $\Delta_i$ are nonnegative. Hence for $j<m$ we have
$x_{i,j+1}\le p\Delta_{i+1}x_{ij}$. It follows that
\[
      x_{im}\le(p\Delta_{i+1})^{m-1},
      \qquad \Delta_i\le(p\Delta_{i+1})^m,
\]
where the second inequality uses \eqref{eq:columns} with $j=m$ again.
Substituting backwards from $\Delta_{N+1}\le\eps/(1-\eps)$ gives the
result, since $(m-1)(1+m+\cdots+m^{N-1})=m^N-1$.
\end{proof}

By \cref{lem:lower}, $x_{1m}$ is positive and tends to zero as $\eps$ tends to
zero. In a monomial family it therefore cannot be the balance. A balance that
tends to zero has zero constant term and nonpositive coefficients at
all positive powers. It cannot be strictly positive. Thus $x_{1m}$
must be a monomial whose exponent is at least $(m-1)m^{N-1}$.
This proves sharpness already for $p=1$. For $m=1$ no positive
exponent is needed.

The same argument gives the sharp bound on the largest exponent for
prescribed, possibly unequal, action counts.
Number the positions so that $d_1=m$. At position $i$ let each player choose a
number from 1 to $d_i$. Duplicate actions as necessary to give each player the
prescribed number of actions. Use $p=1$.
Backward substitution now gives the lower bound
$(d_1-1)\prod_{i>1}d_i=(1-1/m)D$ on the largest exponent, matching
\eqref{eq:sharpupper}.
Indeed, for each number the inequalities apply to the sum of the probabilities
of the actions used to guess it. Each positive probability contributing to a
vanishing total is at most that total and, as before, cannot be the balance.
Thus duplicating actions cannot lower the required exponent.

\lead{Patience.}
The \emph{patience} of a stationary strategy is the reciprocal of its
smallest positive action probability. An action played with probability
$c_a\eps^{k_a}>0$ therefore requires patience at least $1/(c_a\eps^{k_a})$.
For $m=2$ and $N\ge2$, the lower bound on the largest exponent already
follows from the lower bound of Hansen, Kouck\'y and Miltersen on the
patience needed to play Purgatory~\cite[Theorem~3]{HKM}. Ibsen-Jensen
gives the exact least patience for binary Purgatory~\cite[Lemma~8.18]{IJ}.

For each fixed game $G$ with $m$ actions per player, both players
have stationary $\eps$-optimal strategies of patience
$O_G(\eps^{-(m-1)m^{N-1}})$ as $\eps$ tends to zero. This follows from
\eqref{eq:simple}, since each action reserved for the balance has positive
limiting probability. Conversely, by \cref{lem:lower}, every stationary
$\eps$-optimal strategy of Player~I in Generalized Purgatory has patience
$\Omega(\eps^{-(m-1)m^{N-1}})$. This lower bound
holds even if the player is free to choose a different strategy for
each accuracy. The constant in the upper bound can depend on the game.

\lead{The cost of attaining the sharp exponent.}
If $x_{1m}=c\eps^{(m-1)m^{N-1}}$, dividing the bound in \cref{lem:lower} by
$\eps^{(m-1)m^{N-1}}$ and letting $\eps$ tend to zero gives
\[
                               c\le p^{m^N-1}.
\]
Take $p=1/2$. We show that every RUR of such a coefficient $c$ must be long,
even if we allow an arbitrary real algebraic number as the auxiliary root. For
an RUR of total length $B$, write the coefficient
as $G_i(\theta)/G_0(\theta)$. As in \cref{sec:stop}, eliminate $\theta$
using its primitive irreducible polynomial and $G_0(T)X-G_i(T)$.
After clearing denominators the degrees and coefficient bit lengths
are $O(B)$, by the factor bound for the irreducible polynomial.
The resultant is nonzero since $G_0(\theta)\ne0$. Expanding the determinant
gives a bound of $O(B^2)$ on the bit lengths of its coefficients. We divide
out the largest power of $X$ that divides the resultant and apply the Cauchy
bound to the reciprocal polynomial to obtain $c\ge2^{-O(B^2)}$.
Consequently $B=\Omega(m^{N/2})$. For $m=2$ the game table has length
polynomial in $N$ and every nonabsorbing position has value one. By
\cref{thm:game} we can therefore compute a near-optimal pair with a
description of polynomial length if we allow exponents up to $D-1$.
This completes the proof of \cref{thm:exp}.

\lead{Strategies attaining the bound.}
For $0<p\le1/2$ the upper bound on $c$ is attained. We give a slightly
more general argument since it will be useful in \cref{sec:trade}.
Suppose
\begin{equation}\label{eq:tconditions}
        0<t_N\le p\eps,\qquad 0<t_i\le p t_{i+1}^m\quad(i<N).
\end{equation}
At $i$ give guess $j>1$ probability $t_i^{j-1}$ and guess 1 the balance.
For $0<\eps<1$ we have $0<t_i\le p\eps<1/2$, so the sum of the probabilities
assigned to guesses $j>1$ is less than one. Assign $b=1-\eps$
to position 1 and $b+t_i^m$ to positions $2\le i\le N$, keeping the
terminal rewards unchanged. With $t=t_i$, the expected gain above $b$ when
Player~II hides $j$ is at least
\[
                    t x_{ij}-b\sum_{k>j}x_{ik}.
\]
For $j=1$ this lower bound is $t-(t+b)\sum_{k=1}^{m-1}t^k\ge t^m$, since $b\le1-2t$.
For $j>1$ it is
$t^j-b\sum_{k=j}^{m-1}t^k\ge t^m$. For fixed $\eps$, at each move before
absorption the conditional probability of advancing is at least
$p\min_{i,j}x_{ij}>0$, whatever Player~II does. At most $N$ consecutive
advances suffice to win. Thus absorption occurs almost surely. Since the
expected assignment after each move is at least the current assignment,
bounded convergence gives the claimed lower bounds on the expected payoff.
Player~II can use any fixed pure stationary strategy, since all nonabsorbing
positions have value one.
Taking equality throughout \eqref{eq:tconditions} and $\eps_0=1/2$
gives a pair with
$x_{1m}=p^{m^N-1}\eps^{(m-1)m^{N-1}}$.

\clearpage
\section{How the length of a family depends on its exponents}\label{sec:trade}

Theorem~\ref{thm:exp} leaves a gap. For instance, for two actions the
sharp bound on the largest exponent is $2^{N-1}$. Insisting on this
bound may force an exponentially long description, even when every
nonabsorbing position has value one. On the other hand, \cref{thm:game} gives a description of polynomial length
in this case if we allow exponents as large as $2^N-1$. How much of
this increase is necessary?

To answer this question we distinguish the length of a family from the
cost of specifying the interval on which it works. We use the dense RUR
of Section~1, counting each polynomial through its own degree. The
coordinate polynomials need not be reduced modulo the defining polynomial.
In both measures we count the action data, the binary exponents and the
RUR of all coefficients. For the \emph{full length} we also count the
numerator and denominator of $\eps_0$ in binary. When counting the
\emph{family alone} we omit $\eps_0$. In either case the same family
must work against every opponent from every position throughout some
interval $0<\eps\le\eps_0$.

\begin{theorem}\label{t:purg}
Fix $m\ge2$. Consider Generalized Purgatory with $N\ge1$ nonabsorbing
positions, $m$ actions and probability $1/2$ of advancing on a correct
guess, as in \cref{sec:sharp}. Put $E=(m-1)m^{N-1}$. For any integer
$s\ge0$, allow exponents at most $E+s$. For a near-optimal family
for Player~I, and also for a near-optimal pair, the two minima are
\[
\begin{aligned}
\text{family alone}\qquad &\Theta_m\!\left(N^2+\sqrt{\frac{E}{s+1}}\right),\\[4pt]
\text{full length}\qquad &\Theta_m\!\left(N^2+\min\left\{\sqrt E,\frac{E}{s+1}\right\}\right).
\end{aligned}
\]
The constants are independent of $N$ and $s$.
\end{theorem}

Thus even a polynomial additive increase in the largest exponent
leaves the family itself exponentially long. Yet a relative increase
of $1/N^2$ suffices for full length $\Theta_m(N^2)$. The binary
exponents alone already cost this much. If we specify an endpoint
$2^{-b}$ by writing $b$ in binary, the first formula still applies.

The following result shows what we can guarantee for arbitrary games.

\begin{theorem}\label{t:all}
For a finite rational recursive game put $E=D-D/m$ and $Z=L+B_v$.
For either way of counting bits there is a deterministic algorithm
which, given the game and an integer $s\ge0$ in binary, computes a
near-optimal pair with largest exponent at most $\min\{D-1,E+s\}$.
The respective upper bounds on the lengths are
\[
\begin{aligned}
\text{family alone}\qquad &\poly(Z)\left(1+\sqrt{E/(s+1)}\right),\\
\text{full length}\qquad &\poly(Z)\left(1+\min\{\sqrt E,E/(s+1)\}\right).
\end{aligned}
\]
For each choice the time is polynomial in the indicated bound and
the bit length of $s$. We can also start with an RUR of the values
and use its length in place of $B_v$.
\end{theorem}

\noindent In particular, we can guarantee exponents at most $(1+1/R)E$ in time polynomial
in $Z$ and $R$ for every integer $R\ge m$. Here $E$ is the sharp
bound for the given action counts. An individual game may admit
optimal pure strategies.

\newpage
\subsection*{Proof for arbitrary recursive games}
We prove Theorem~\ref{t:all} using \cref{sec:forward,sec:exact}.
Theorem~\ref{thm:game} supplies the values in time polynomial in $Z$. In each order
of positions of the same nonzero value, number them starting at one and
put $P_i=\prod_{j<i}d_j$. The local construction gives terms $c z_i^k$,
where $0\le k<d_i$ and $kP_i\le E$. The constants $c$ have power-basis
coordinates of polynomial length in $Z$. For a suitable positive integer $a$ polynomially
bounded in $Z$ we can take $\kappa=2^{-a}$, common to both players.
It suffices to have
\[
           0<z_i\le\kappa\eps,\qquad z_{i+1}\le\kappa z_i^{d_i},
            \qquad 0<\eps\le1 .
\]
An empty order needs no scales. If $m=1$ all exponents are zero.

\lead{Varying the exponent bound.}
Use any integer $R\ge m$ in place of the radix $m$ in \cref{sec:scales}. Write
\[
  P_i=R h_i+r_i,\quad 1\le r_i\le R,\qquad
  q_i=P_i+h_i,\quad z_i=\kappa^{i r_i}\eps^{q_i},
  \quad \eps_0=\kappa^{NR}.
\]
The positive remainder is important. If $d_i r_i=Rt+r_{i+1}$, then
$t\ge0$ and $q_{i+1}=d_iq_i+t$. Thus $z_i\le\kappa\eps$ and
\[
 \frac{z_{i+1}}{\kappa z_i^{d_i}}
 =\kappa^{r_{i+1}-1-iRt}\eps^t
 \le\kappa^{r_{i+1}-1+(N-i)Rt}\le1 .
\]
For $k>0$ we have $kq_i<(1+1/R)kP_i\le(1+1/R)E$.
Also $d_iP_i-(d_i-1)q_i=(R-d_i+1)h_i+r_i\ge1$.
Thus every exponent is below $D$. Taking $R=\max\{m,\lceil E/(s+1)\rceil\}$
gives $kq_i\le E+s$ by integrality. The coefficients have the form
$c\kappa^b$ with $b\le NmR$. Writing out the coefficients and endpoint
costs at most $\poly(Z)R$ bits.

\lead{Encoding large powers in a common RUR.}
Suppose all powers $b$ are at most $U\ge1$.
Choose a nonzero generator $\alpha$ of the value field as in \cref{sec:exact},
using $1$ in the rational case. For a supplied RUR we can likewise
use its root if nonzero, even if it generates a larger field.
Let $f$ be the primitive minimal polynomial of $\alpha$.
Put $T=\lceil\sqrt U\rceil$,
$\beta=\kappa^T$ and $\theta=\beta\alpha$. The defining polynomial
$f(X/\beta)$ and the scaled isolating interval specify $\theta$ with
the same field degree as $\alpha$. For $b=qT+r$ with $0\le r<T$,
take the reduced polynomial $H$ with $H(\alpha)=c\kappa^r\alpha^{-q}$.
The coordinate polynomial is
\[
              G(X)=X^q H(X/\beta),\qquad G(\theta)=c\kappa^b .
\]
Leave $G$ unreduced. The $q$ initial zeros cost $O(q)$ bits. To see the cost of
the remaining slots, write multiplication by $\alpha^{-1}$ in the power
basis as an integer matrix divided by an integer, all of polynomial bit
length in $Z$. Raising it to power $q$ gives entries of bit length at
most $(1+q)\poly(Z)$ by repeated matrix multiplication with a common
denominator. The other scalings cost at most $T\poly(Z)$ bits per nonzero
slot. Thus the whole RUR with denominator one costs $T\poly(Z)$ bits.

For the family alone take $U=NmR$ in this construction. The endpoint
exponent $aNR$ is short in binary. For full length use the first
construction when $(s+1)^2>E$. Otherwise use the sharp choice $z_1=\kappa\eps$,
$z_{i+1}=\kappa z_i^{d_i}$ with endpoint $1/2$. In this case
the exponent of $\kappa$ in $z_i$ is at most $iP_i$ by induction,
so take $U=NE$ when $E>0$. All computations have the asserted polynomial
cost, since $N,m\le L$ and the largest powers actually computed in the
compressed RUR are of order $T$ up to polynomial factors in $Z$.
\hfill$\square$

\newpage
\subsection*{Lower bounds for the symbolic family}
For the lower bounds in \cref{t:purg} we apply the proof of
\cref{lem:lower} at every position of the same game, with $p=1/2$. In particular a reset always takes us back to
position~1.

Number the levels backwards, so that $\ell=N-i+1$ at position $i$.
Let $x_\ell$ be the probability of guessing $m$ there, and put
$E_\ell=(m-1)m^{\ell-1}$. In particular $E_N=E$.
For fixed $0<\eps<1$ in the interval of validity let $w_i$ be the worst
payoff of the strategy from $i$, $w_{N+1}=1$, and
$\Delta_i=(w_i-w_1)/w_1$. The column inequalities in \cref{lem:lower} give
\[
 0<x_\ell\le(p\Delta_{i+1})^{m-1},\qquad
 0\le\Delta_i\le p x_\ell\Delta_{i+1}\le(p\Delta_{i+1})^m,
 \qquad \Delta_{N+1}\le\frac{\eps}{1-\eps}.
\]
Using the final bound on $\Delta_i$ at each successive position gives
\begin{equation}\label{eq:size}
 x_\ell\le 2^{-(m^\ell-1)}
              \left(\frac{\eps}{1-\eps}\right)^{E_\ell}.
\end{equation}
Each $x_\ell$ tends to zero and cannot be the balance. A balance tending
to zero has zero constant term and nonpositive higher coefficients.
Hence $x_\ell=c_\ell\eps^{k_\ell}$ with $c_\ell>0$ and
$k_\ell\ge E_\ell$. The $N$ binary exponents cost $\Omega_m(N^2)$ bits.

\lead{The exponents constrain one another.}
Instead retain $x_\ell$ in the middle bound on $\Delta_i$. Substitution gives
\[
 x_\ell\le\left(p^\ell\frac{\eps}{1-\eps}
                    \prod_{r<\ell}x_r\right)^{m-1}.
\]
Comparing orders at zero yields $k_\ell\ge(m-1)(1+\sum_{r<\ell}k_r)$.
The $E_\ell$ satisfy equality. Thus the excesses $a_\ell=k_\ell-E_\ell$
satisfy
\[
                     a_\ell\ge(m-1)\sum_{r<\ell}a_r.
\]
Suppose $j$ is the first level with positive excess. The sum through
level $j$ is at least one. Each subsequent term multiplies the partial
sum by at least $m$. For $j<N$ this forces
$s\ge a_N\ge(m-1)m^{N-j-1}$. Therefore $E/(s+1)=O_m(m^{j-1})$,
also true if $j=N$.

Every level $\ell$ with zero excess has $c_\ell\le2^{-(m^\ell-1)}$
by~\eqref{eq:size} at the limit. The resultant estimate in \cref{sec:sharp}
gives $-\log_2 c_\ell=O(B^2)$ for a positive coefficient in any dense
RUR of length at most $B$. Use level $j-1$ if $j>1$, or level $N$ if
there is no excess. For $j=1$ the ratio $E/(s+1)$ is bounded in terms of
$m$. It follows that some coefficient alone
requires $\Omega_m(\sqrt{E/(s+1)})$ bits, even if it can have its own
RUR. We have made no charge for the endpoint.

\lead{Charging the endpoint.}
Write $B$ for the full length and $B_0$ for the length of the family
alone. At $e=\min\{1/4,\eps_0\}$ we have $\log_2(1/e)\le B+2$.
By~\eqref{eq:size}, $c_N e^s\le(2/3)^E$, since $m^N-1\ge E$.
Taking logarithms gives $E=O(B_0^2+sB)$. Hence $B=\Omega(\sqrt E)$
if $B\ge s$ and $B=\Omega(E/s)$ otherwise. Together with the binary
exponents this gives the lower bound for the full length.

The two minima need not be attainable together, even up to constant
factors. For $s=\lfloor E^{1/4}\rfloor$, full length $O_m(\sqrt E)$
forces $B_0=\Omega_m(\sqrt E)$ by the same inequality. Yet the family
alone can have length $O_m(E^{3/8})$, as we now show.

\newpage
\subsection*{Matching descriptions in the same game}
We now prove the upper bounds in \cref{t:purg}. As in
\cref{sec:sharp}, at level $\ell$ give guess $a>1$ probability
$t_\ell^{a-1}$ and guess~1 the balance. Player~II may always play
a fixed pure action. With our reverse numbering and $p=1/2$,
the sufficient conditions \eqref{eq:tconditions} become
\[
    0<t_1\le\eps/2,\qquad 0<t_\ell\le t_{\ell-1}^m/2\quad(\ell>1).
\]
We give two choices for the $t_\ell$. The first attains the sharp
exponent bound and the second uses the extra exponents allowed.

\lead{Encoding the sharp family.}
Put $P_\ell=m^{\ell-1}$ and take
\[
      t_\ell=2^{1-2P_\ell}\eps^{P_\ell}.
\]
Here $t_1=\eps/2$ and $t_\ell/t_{\ell-1}^m=2^{1-m}\le1/2$.
Take $\eps_0=1/2$. The
largest exponent is $E$. Fix $j=\lceil N/2\rceil$ and use the root
$\theta_j=2^{-2P_j}$ of $2^{2P_j}X-1$ with isolating interval $(0,1)$.
For $\ell<j$ encode the coefficients as ordinary rational constants.
For $\ell\ge j$ the coefficient of guess $a>1$ is represented by
\[
                       2^{a-1}X^{(a-1)m^{\ell-j}}
               \quad\text{at }X=\theta_j .
\]
The denominator is one. The lower levels and defining polynomial together
cost $O_m(m^{j-1})$ bits. The dense coordinate lists for higher levels
cost $O_m(m^{N-j})$ in total by geometric summation. In fact, for
fixed $m$, each of these polynomials has only one nonzero coefficient
of bounded bit length. All the remaining slots cost a constant number
of bits each. The binary exponents
cost $O_m(N^2)$. This gives the sharp family in $O_m(N^2+\sqrt E)$ bits.

\lead{Trading a coefficient for a power of the accuracy.}
If $s\ge m-1$, now take the least $j\in\{1,\ldots,N\}$ with $(m-1)m^{N-j}\le s$.
For levels $\ell\ge j$ replace $\theta_j$ by $\eps$ in the preceding
formula and restrict to $\eps\le\theta_j$. Equivalently, set
\[
                 t_\ell=2\eps^{P_\ell+m^{\ell-j}}
                 \quad (\ell\ge j).
\]
At level $j$ the change can only decrease $t_j$, and at higher levels the ratio
$t_\ell/t_{\ell-1}^m$ stays $2^{1-m}$. The largest added exponent
is $(m-1)m^{N-j}$. Minimality gives
$m^{j-1}=O_m(1+E/(s+1))$. Writing the low-level constants and the endpoint
as explicit fractions costs $O_m(m^{j-1})$ bits. Alternatively, compress
just the first $j-1$ levels by the sharp construction and record the
endpoint exponent $2P_j$ in binary. This costs $O_m(\sqrt{m^{j-1}}+N)$
bits besides the action exponents. For $j=1$ the lower part is empty.
Taking the better available construction proves both upper bounds,
including $s<m-1$ by the sharp family alone.

One can also retain the upper bound $D-1$ of \cref{thm:game}.
For $N=1$ use the sharp family. For $N\ge2$ replace $j=1$ by $j=2$
if necessary. This changes the cost by at most a factor depending on
$m$, and the extra exponent is then at most
$(m-1)m^{N-2}\le m^{N-1}-1=D-1-E$.\hfill$\square$

\small
\begin{thebibliography}{99}
\setlength{\itemsep}{4pt}

\bibitem{AM}
D.~Andersson and P.~B.~Miltersen.
The complexity of solving stochastic games on graphs.
In \emph{Algorithms and Computation} (ISAAC 2009), LNCS 5878,
112--121. Springer, 2009. \doi{10.1007/978-3-642-10631-6_13}.
See also \href{https://cs.au.dk/fileadmin/site_files/cs/PhD/PhD_Dissertations__pdf/koda_thesis.pdf\#page=68}{Paper~2 of Andersson's thesis}.

\bibitem{AC}
A.~Asadi and K.~Chatterjee.
The computational complexity of concurrent stochastic games:
exact value and approximation. \ax{2611.30447v1}, 2026.

\bibitem{ACIT}
A.~Asadi, K.~Chatterjee, R.~Ibsen-Jensen and P.~Totzke.
Approximating the values of concurrent stochastic games in polynomial
time. \ax{2612.28612v1}, 2026.

\bibitem{AO}
L.~Attia and M.~Oliu-Barton.
Shapley--Snow kernels, multiparameter eigenvalue problems, and stochastic
games. \emph{Mathematics of Operations Research} 46(3), 1181--1202, 2021.
\doi{10.1287/moor.2020.1104}. Numbering follows \ax{1810.08798v2}.

\bibitem{BPR}
S.~Basu, R.~Pollack and M.-F.~Roy.
\emph{Algorithms in Real Algebraic Geometry}. Second edition,
Algorithms and Computation in Mathematics 10, Springer, 2006.
\doi{10.1007/3-540-33099-2}.

\bibitem{COS}
K.~Chatterjee, M.~Oliu-Barton and R.~Saona.
Value-positivity for matrix games.
\emph{Mathematics of Operations Research} 50(4), 2502--2525, 2025.
\doi{10.1287/moor.2022.0332}.

\bibitem{AHK}
L.~de Alfaro, T.~A.~Henzinger and O.~Kupferman.
Concurrent reachability games.
\emph{Theoretical Computer Science} 386(3), 188--217, 2007.
\doi{10.1016/j.tcs.2007.07.008}.
Numbering follows the
\href{https://luca.dealfaro.com/papers/07/crg-tcs07.pdf}{authors' version}.

\bibitem{Everett}
H.~Everett. Recursive games.
In M.~Dresher, A.~W.~Tucker and P.~Wolfe, editors,
\emph{Contributions to the Theory of Games, Volume III},
Annals of Mathematics Studies 39, 47--78.
Princeton University Press, 1957.
\doi{10.1515/9781400882151-004}.

\bibitem{F}
S.~K.~S.~Frederiksen.
\emph{Semi-algebraic Tools for Stochastic Games}.
\href{https://pure.au.dk/ws/files/428892444/Thesis.pdf}{PhD thesis},
Aarhus University, 2015.

\bibitem{FM}
S.~K.~S.~Frederiksen and P.~B.~Miltersen.
Monomial strategies for concurrent reachability games and other stochastic
games. In \emph{Reachability Problems}, LNCS 8169, 122--134.
Springer, 2013. \doi{10.1007/978-3-642-41036-9_12}.

\bibitem{HIM}
K.~A.~Hansen, R.~Ibsen-Jensen and P.~B.~Miltersen.
The complexity of solving reachability games using value and strategy
iteration. \emph{Theory of Computing Systems} 55(2), 380--403, 2014.
\doi{10.1007/s00224-013-9524-6}. Preprint, \ax{1007.1812}.

\bibitem{HKLMT}
K.~A.~Hansen, M.~Kouck\'y, N.~Lauritzen, P.~B.~Miltersen and
E.~P.~Tsigaridas.
Exact algorithms for solving stochastic games.
In \emph{Proceedings of STOC}, 205--214, 2011.
\doi{10.1145/1993636.1993665}. Extended version, \ax{1202.3898}.

\bibitem{HKM}
K.~A.~Hansen, M.~Kouck\'y and P.~B.~Miltersen.
Winning concurrent reachability games requires doubly-exponential patience.
In \emph{Proceedings of LICS}, 332--341, 2009.
\doi{10.1109/LICS.2009.44}.

\bibitem{IJ}
R.~Ibsen-Jensen.
Concurrent games. In N.~Fijalkow, editor, \emph{Games on Graphs.
From Logic and Automata to Algorithms}, Chapter~8, 286--311,
\ax{2305.10546v2}, 2025.

\bibitem{KLL}
R.~Kannan, A.~K.~Lenstra and L.~Lov\'asz.
Polynomial factorization and nonrandomness of bits of algebraic and
some transcendental numbers.
\emph{Mathematics of Computation} 50(181), 235--250, 1988.
\doi{10.1090/S0025-5718-1988-0917831-4}.

\bibitem{LLL}
A.~K.~Lenstra, H.~W.~Lenstra, Jr. and L.~Lov\'asz.
Factoring polynomials with rational coefficients.
\emph{Mathematische Annalen} 261(4), 515--534, 1982.
\doi{10.1007/BF01457454}.

\bibitem{M}
P.~B.~Miltersen.
Existence and computation of monomial families of near-optimal
strategies for recursive games. \ax{2608.08017v1}, 2026.

\bibitem{OB}
M.~Oliu-Barton. New algorithms for solving zero-sum stochastic games.
\emph{Mathematics of Operations Research} 46(1), 255--267, 2021.
\doi{10.1287/moor.2020.1055}. Preprint, \ax{1810.13019v3}.

\bibitem{Peng}
X.~Peng.
Polynomial-time value approximation and near-optimal play in concurrent
stochastic games.
\href{https://hexagonmath.org/2612.02437v1}{Hexagon 2612.02437v1}, 2026.
\end{thebibliography}
\end{document}